\documentclass[aps,prl,reprint,letterpaper,longbibliography,nofootinbib,floatfix,preprintnumbers]{revtex4-2}

\usepackage[T1]{fontenc}
\usepackage{lmodern}
\usepackage{amsmath,amssymb,bm,mathtools,array,booktabs}
\usepackage{microtype}
\usepackage{xcolor}
\usepackage{tikz}
\usetikzlibrary{arrows.meta,positioning,calc,decorations.pathmorphing}
\usepackage[colorlinks=true,linkcolor=blue!55!black,citecolor=blue!55!black,
  urlcolor=blue!55!black]{hyperref}

\newcommand{\dd}{\mathrm d}
\newcommand{\ii}{\mathrm i}
\newcommand{\ee}{\mathrm e}
\newcommand{\cA}{\mathcal A}
\newcommand{\cG}{\mathcal G}

\newcommand{\cM}{\mathcal M}
\newcommand{\cN}{\mathcal N}
\newcommand{\cO}{\mathcal O}
\newcommand{\cX}{\mathcal X}

\DeclareRobustCommand{\orcidlink}[1]{%
  \,\href{https://orcid.org/#1}{%
    \raisebox{-0.2ex}{\begin{tikzpicture}[x=1pt,y=1pt]
      \fill[lime!70!green!85!black] (0,0) circle (4.5);
      \draw[white,line width=0.65pt] (-1.8,-2.0) -- (-1.8,0.9);
      \fill[white] (-1.8,1.9) circle (0.45);
      \draw[white,line width=0.65pt] (-0.3,-2.0) -- (-0.3,2.0) -- (1.0,2.0)
        arc (90:-90:2.0) -- cycle;
    \end{tikzpicture}}%
  }%
}
\begin{document}
\hyphenation{coun-ter-term coun-ter-terms}

\preprint{KA-TP-52-2026, P3H-26-118}

\title{Local Cancellations in Multiloop Amplitudes from Schwinger-Parameter Geometry}

\author{Yingxuan Xu\orcidlink{0000-0001-6135-8864}}
\email{yingxuan.xu@kit.edu}
\affiliation{Institute for Theoretical Physics, KIT, Wolfgang-Gaede-Stra{\ss}e 1, 76131 Karlsruhe, Germany}

\begin{abstract}
Finite scattering amplitudes are assembled from individually divergent Feynman
integrals. We show that gauge cancellations, ultraviolet renormalization, and
infrared subtraction can be performed locally in Schwinger-parameter space before
integration. Multiloop amplitudes can thus be expressed directly as finite
integrals in four space-time dimensions without tensor reduction or reduction to
master integrals. We demonstrate this approach by computing the complete two-loop
$T_F C_F$ QCD contribution to triple-Higgs production with exact top-quark and
Higgs masses at a physical phase-space point in 57 minutes on a personal laptop.
\end{abstract}

\maketitle

\section*{Introduction}

Individual Feynman diagrams are generally divergent and gauge dependent.
The renormalized and infrared-subtracted scattering amplitude, however,
is finite and gauge invariant.
Gauge identities relate diagrams of the same loop order, ultraviolet
renormalization removes short-distance divergences through lower-loop
counterterms, and infrared subtraction cancels long-distance soft and
collinear singularities.

In conventional calculations, divergences are regularized in
$D=4-2\epsilon$ dimensions, and tensor integrals obtained from the Feynman rules
are decomposed into scalar integrals and reduced to a basis of master
integrals~\cite{tHooft:1972tcz,Passarino:1978jh,Chetyrkin:1981qh,
Laporta:2000dsw,Klappert:2020nbg,Henn:2013pwa}.
These master integrals must be evaluated as Laurent series in $\epsilon$,
even when the final result is finite.
Can gauge, ultraviolet, and infrared cancellations instead be carried
out before integration?

While local subtraction schemes have been developed in momentum
space~\cite{Soper:1999xk,Catani:2008xa,Becker:2010ng,Sborlini:2016gbr,Anastasiou:2018rib,Anastasiou:2020sdt,Capatti:2020xjc,Capatti:2022tit,Anastasiou:2026xlu},
combining these contributions there is hindered by their different
propagators, loop momenta, or singular regions.
In Schwinger parametrization~\cite{Schwinger:1951nm}, by contrast,
Gaussian integration eliminates the loop momenta analytically and maps
each diagram onto a simplex of Schwinger parameters, retaining exact mass
and kinematic dependence.
Setting a Schwinger parameter to zero contracts an internal line and
identifies the corresponding boundary face with the simplex of the
contracted graph.
In Ref.~\cite{Xu:2026pnn}, we showed how Ward identities relate
different Feynman diagrams through their common boundaries, allowing
gauge cancellations to be organized before integration.
To obtain finite integrals, ultraviolet renormalization and infrared
subtraction must also be incorporated into this representation.

In this Letter, we show how all three types of cancellations can be
performed locally in a common Schwinger-parameter space before
integration.
The finite $\epsilon\times(1/\epsilon)$ contributions from dimensional
regularization are determined analytically.
Multiloop amplitudes can thus be expressed directly as finite integrals
in four space-time dimensions without tensor reduction or reduction
to master integrals.
We validate this framework against exact one- and two-loop benchmarks,
including simultaneous ultraviolet and infrared subtraction, and apply
it to the complete two-loop $T_F C_F$ QCD contribution to triple-Higgs
production in gluon
fusion~\cite{Plehn:2005nk,Maltoni:2014eza,Papaefstathiou:2015paa,deFlorian:2019app},
whose entire physical region lies above the top-quark pair threshold.
All $588$ two-loop diagrams are evaluated with full mass dependence
at a physical phase-space point in $57$ minutes on a personal laptop.

\section*{Gauge Cancellations on Shared Boundaries}

In Schwinger parametrization~\cite{Schwinger:1951nm}, we assign a
Schwinger parameter $t_e\geq 0$ to each internal line $e$ of an $L$-loop graph
$G$, with momentum $q_e$ and mass $m_e$. Writing each propagator as an integral
over $t_e$ (Appendix~\ref{app:gauss}) turns the product of propagators into an
exponential of a quadratic form in the loop momenta $\ell_a$,
\begin{equation}
  \sum_e t_e(q_e^2-m_e^2)
  =\sum_{a,b=1}^{L} M_{ab}(\ell_a-\ell_a^*)\cdot(\ell_b-\ell_b^*)-\Phi_G.
  \label{eq:complete-square}
\end{equation}
Here $M$ is an $L\times L$ matrix whose determinant $U_G=\det M$ is the first
Symanzik polynomial, $\ell_a^*$ are linear combinations of the external momenta,
and $\Phi_G$ is independent of the loop momenta (Appendix~\ref{app:gauss}).
Writing $t_e=\tau\alpha_e$ with $\tau=\sum_e t_e$ gives $M(t)=\tau M(\alpha)$
and $\Phi_G(t)=\tau\Phi_G(\alpha)$. Here
$\Phi_G(\alpha)=-\sum_e\alpha_e[q_e(\ell^*(\alpha))^2-m_e^2]$ is the ratio of the second
to the first Symanzik polynomial~\cite{Brown:2011pj,Xu:2026pnn} and is positive
in the Euclidean region.

For a diagram with numerator $\cN_G(\ell)$, we shift $\ell_a = \ell_a^* + \xi_a$
and integrate out $\xi_a$ in $D = 4 - 2\epsilon$ dimensions. The Gaussian
integration produces a factor $U_G(\alpha)^{-2+\epsilon}$ and contracts pairs
of $\xi_a$ in $\cN_G(\ell^* + \xi)$ (Appendix~\ref{app:gauss}). This evaluates
tensor numerators directly without traditional tensor reduction. Carrying out
the $\tau$ integral then leaves an integral over the simplex
\begin{equation}
  \Delta_G=\left\{\alpha_e\geq 0:\sum_e\alpha_e=1\right\},
\end{equation}
with measure $\dd\mu_G(\alpha)=\delta(1-\sum_e\alpha_e)\prod_e\dd\alpha_e$.

Contracting an internal line $e$ of $G$ corresponds to setting $\alpha_e=0$.
When $G/e$ retains the same number of loops as $G$, this boundary coincides
with the simplex of the contracted graph,
\begin{equation}
  \left.\Delta_G\right|_{\alpha_e=0}\simeq\Delta_{G/e},
\end{equation}
where $M$, $U_G\neq 0$, and $\Phi_G$ reduce to those of $G/e$. Identifying shared boundary
faces across all $L$-loop graphs defines a single Schwinger-parameter space,
\begin{equation}
  \cX_L=\left(\bigsqcup_G\Delta_G\right)/{\sim}.
\end{equation}
For the detailed construction of $\cX_L$ and the proof of gauge cancellations
on shared boundaries, see Ref.~\cite{Xu:2026pnn}. For example,
contracting an external momentum $p$ with a scalar QED vertex gives
\begin{equation}
  \frac{p\cdot(2\ell+p)}{D(\ell)\,D(\ell+p)}
  =\frac{1}{D(\ell)}-\frac{1}{D(\ell+p)},
\end{equation}
with $D(q)=q^2-m^2+\ii 0$. Each term eliminates one propagator and thus lands
on a boundary $\Delta_{G/e}$ in $\cX_L$, where contributions
from different diagrams and contact interactions cancel via Ward
identities~\cite{Ward:1950xp} before integration.

Because the canceling diagrams differ in their number of propagators $E_G$,
their simplices have different dimensions. Rescaling the remaining parameters to
$z_i=\alpha_i/(1-\alpha_e)$ ($i\neq e$) projects $\Delta_G$ onto the boundary
$\Delta_{G/e}$, lifting any boundary integral onto $\Delta_G$:
\begin{equation}
  \int_{\Delta_{G/e}}\!\dd\mu_{G/e}(z)\,F(z)
  =(E_G-1)\int_{\Delta_G}\!\dd\mu_G(\alpha)\,F(z).
  \label{eq:boundary-lift}
\end{equation}
This places all contributions at a given loop order on a common
Schwinger-parameter space.

\section*{Ultraviolet Renormalization}

Ultraviolet renormalization relates an $L$-loop graph $G$ to the contracted
graph $G/\gamma$, obtained by shrinking a divergent $h$-loop subgraph $\gamma$
into a local counterterm~\cite{Zimmermann:1969jj}. In Schwinger parameters,
contracting $\gamma$ maps a boundary of $\Delta_G$ onto
$\Delta_{G/\gamma}\subset\cX_{L-h}$, allowing subdivergences to be subtracted
directly in parameter space~\cite{Cvitanovic:1974uf,Cvitanovic:1974sv,
Aoyama:2005kf,Bergere:1974zh,Brown:2011pj}. Working in $D=4-2\epsilon$
dimensions, we subtract each subdivergence locally on $\Delta_{G/\gamma}$ and
evaluate all $\epsilon\times(1/\epsilon)$ contributions analytically, leaving
finite four-dimensional integrals.

Ultraviolet subdivergences of $\gamma\subset G$ arise as
$\rho=\sum_{e\in\gamma}\alpha_e\to 0$~\cite{Hepp:1966eg,Bergere:1974zh}.
Writing $\alpha_i=\rho y_i$ ($i\in\gamma$) and $\alpha_j=(1-\rho)z_j$
($j\notin\gamma$) decomposes $\Delta_G$ into the subgraph scale $\rho\in[0,1]$,
the internal parameters $y\in\Delta_\gamma$ of $\gamma$, and the parameters
$z\in\Delta_{G/\gamma}$ of $G/\gamma$. As $\rho\to 0$, $U_G$ and $\Phi_G$
factorize onto $G/\gamma$ (Appendix~\ref{app:gauss}):
\begin{align}
  U_G(\rho;y,z)
  &=\rho^h(1-\rho)^{L-h}U_\gamma(y)U_{G/\gamma}(z)+\cO(\rho^{h+1}),\nonumber\\
  \Phi_G(\rho;y,z)
  &=(1-\rho)\Phi_{G/\gamma}(z)+\cO(\rho).
  \label{eq:uv-factorization}
\end{align}
At $\rho=0$, $\Phi_G$ reduces to $\Phi_{G/\gamma}(z)$ independent of
$y\in\Delta_\gamma$. Thus, in the short-distance limit, the external kinematics
and remaining propagators decouple completely from the internal variables $y$
of $\gamma$.

In these coordinates, a logarithmically divergent one-loop subgraph produces
the $\rho$ integral $\int_0^1\dd\rho\,\rho^{-1+\epsilon}f(\rho,y,z;\epsilon)$
inside the remaining integrals over $y\in\Delta_\gamma$ and
$z\in\Delta_{G/\gamma}$, with $f$ finite at $\rho=0$
(Appendix~\ref{app:gauss}). Expanding around $\epsilon=0$ gives
\begin{align}
  &\int_0^1\frac{\dd\rho}{\rho^{1-\epsilon}}f(\rho,y,z;\epsilon)\nonumber\\
  &\quad=\int_0^1\frac{\dd\rho}{\rho}\big[f(\rho,y,z;0)-f(0,y,z;0)\big]
  \nonumber\\
  &\qquad+\frac{f(0,y,z;0)}{\epsilon}+f_\epsilon'(0,y,z;0)+\cO(\epsilon),
  \label{eq:uv-sub}
\end{align}
where $f_\epsilon'(0,y,z;0)=\partial_\epsilon f(0,y,z;\epsilon)|_{\epsilon=0}$.

The first term on the right-hand side is finite at $\rho=0$ and gives a
four-dimensional integral over $(\rho,y,z)$ directly. The remaining two terms
live at the $\rho=0$ boundary, whereas the counterterm for $G/\gamma$ is
defined purely on $\Delta_{G/\gamma}$ and carries no subgraph variables $y$.
Integrating $f(0,y,z;0)/\epsilon$ over $y\in\Delta_\gamma$ collapses $\gamma$
into a local $1/\epsilon$ pole on $\Delta_{G/\gamma}$ proportional to the
contracted graph,
canceling the counterterm pointwise before integrating over $z$. Because
$f(0,y,z;\epsilon)$ enters divided by $\epsilon$, its derivative
$f_\epsilon'(0,y,z;0)$ captures all finite $\epsilon\times(1/\epsilon)$
contributions from the $D$-dimensional measure, Dirac algebra, and Schwinger
parameters. Integrating it analytically over $y\in\Delta_\gamma$ places the
exact finite remainder onto $\Delta_{G/\gamma}$, preserving gauge invariance
without separate finite counterterms (Appendix~\ref{app:gauss}). One-loop QCD
subdivergences from quark self-energies, quark-gluon vertices, and top-Yukawa
vertices all take the form of Eq.~\eqref{eq:uv-sub} and cancel pointwise
against their counterterms on $\Delta_{G/\gamma}$ (Appendix~\ref{app:gauss} and
Supplemental Material).

In the physical scattering region, internal thresholds require deforming the
integration contour so that
$\operatorname{Im}\Phi_G<0$~\cite{Landau:1959fi,Xu:2026pnn}.
Pointwise subtraction on $\Delta_{G/\gamma}$ requires the deformed contour of
$G$ to match that of $G/\gamma$ at $\rho=0$. Appendix~\ref{app:contour}
constructs a shift that vanishes on $\gamma$ and reduces to that of $G/\gamma$
as $\rho\to 0$, preserving Eq.~\eqref{eq:uv-sub}.

\section*{Infrared Subtraction}

Ultraviolet divergences arise when the Schwinger parameters of a subgraph
vanish. Infrared singularities occur in the opposite regime, when the
parameters $t_e$ of soft or collinear massless lines grow much larger than
those of the hard lines. The simplex parameters $\alpha_e$ of the hard lines
then approach zero and contract them onto a boundary of $\Delta_G$. Because
soft and collinear singularities factorize universally in these
limits~\cite{Catani:1998bh,Becher:2009cu}, they can likewise be subtracted on
the boundaries.

To see how overlapping soft and collinear singularities are removed inside a
single four-dimensional integral, consider the massless one-loop scalar box with
$p_i^2=0$, $p_1+p_2=p_3+p_4$, $s=(p_1+p_2)^2$, and $t=(p_1-p_3)^2$:
\begin{align}
  I_{\mathrm{box}}(s,t;\epsilon)
  ={}&\big(\mu^2\ee^{\gamma_E}\big)^\epsilon\Gamma(2+\epsilon)\nonumber\\
  &\times\int_{\Delta_{\mathrm{box}}}\!\dd\mu_{\mathrm{box}}(\alpha)\,
  \big(\Phi_{\mathrm{box}}(\alpha)-\ii 0\big)^{-2-\epsilon},
\end{align}
where $\Phi_{\mathrm{box}}(\alpha)=-s\,\alpha_1\alpha_3-t\,\alpha_2\alpha_4$, with
$(\alpha_1,\alpha_3)$ and $(\alpha_2,\alpha_4)$ labeling the opposite pairs of
internal lines in the $s$ and $t$ channels. Setting $\alpha_1=0$ or $\alpha_3=0$
reduces $\Phi_{\mathrm{box}}$ to $-t\,\alpha_2\alpha_4$, giving two $t$-channel
massless triangles $I_{\mathrm{tri}}(t;\epsilon)$, while $\alpha_2=0$ or
$\alpha_4=0$ gives two $s$-channel triangles $I_{\mathrm{tri}}(s;\epsilon)$
(Supplemental Material). On the face $\alpha_1=0$, $\alpha_2=0$ and
$\alpha_4=0$ correspond to collinear limits, while their intersection
$\alpha_3\to 1$ is the soft limit.

To subtract these four triangles pointwise inside $I_{\mathrm{box}}$, we
express each triangle as an integral over $\Delta_{\mathrm{box}}$ sharing the
same factor $(\Phi_{\mathrm{box}}(\alpha)-\ii 0)^{-2-\epsilon}$. For
$\alpha_1=0$, substituting $(\alpha_2,\alpha_3,\alpha_4)=(1-\alpha_1)z$ with
$z\in\Delta_{\mathrm{tri}}$ and integrating out $\alpha_1$ verifies
(Supplemental Material)
\begin{align}
  \frac{1}{s}I_{\mathrm{tri}}(t;\epsilon)
  &=\big(\mu^2\ee^{\gamma_E}\big)^\epsilon\Gamma(2+\epsilon)\nonumber\\
  &\quad\times\int_{\Delta_{\mathrm{box}}}\!\dd\mu_{\mathrm{box}}(\alpha)\,
  \frac{\alpha_3\big(\Phi_{\mathrm{box}}(\alpha)-\ii 0\big)^{-2-\epsilon}}
       {(1-\alpha_1)^{1-2\epsilon}}.
  \label{eq:ir-embed}
\end{align}

Subtracting the four lifted triangles replaces the numerator $1$ of
$I_{\mathrm{box}}$ by $1-\sum_{k=1}^4\alpha_{k+2}/\bar{\alpha}_k^{1-2\epsilon}$,
where $\bar{\alpha}_k=1-\alpha_k$ and $\alpha_{k+4}=\alpha_k$. At $\epsilon=0$,
the simplex constraint $\sum_{k=1}^4\alpha_k=1$ factors out the combinations
$\alpha_1\alpha_3$ and $\alpha_2\alpha_4$ appearing in $\Phi_{\mathrm{box}}$.
This renders every collinear and soft limit integrable in $D=4$ without a finite
$\epsilon^0$ remainder (Supplemental Material). Taking $\epsilon\to 0$ gives the
infrared-subtracted box~\cite{Bern:1993kr} as a single four-dimensional integral:
\begin{align}
  I_{\mathrm{box}}^{\mathrm{fin}}(s,t)
  &=\lim_{\epsilon\to 0}\!\left[
  I_{\mathrm{box}}(s,t;\epsilon)
  -\frac{2}{t}I_{\mathrm{tri}}(s;\epsilon)
  -\frac{2}{s}I_{\mathrm{tri}}(t;\epsilon)\right]\nonumber\\
  &=-\int_{\Delta_{\mathrm{box}}}\!\dd\mu_{\mathrm{box}}(\alpha)\nonumber\\
  &\quad\times
  \frac{\alpha_1\alpha_3(\bar{\alpha}_1^{-1}+\bar{\alpha}_3^{-1})
       +\alpha_2\alpha_4(\bar{\alpha}_2^{-1}+\bar{\alpha}_4^{-1})}
       {(s\alpha_1\alpha_3+t\alpha_2\alpha_4+\ii 0)^2}.
  \label{eq:ir-box-fin}
\end{align}

Ultraviolet and infrared divergences can also be subtracted simultaneously.
Consider replacing the propagator $1/q^2$ between the on-shell legs of the
massless triangle by $B(q^2)/q^2$, where $B(q^2)$ is a massive scalar bubble of
mass $m_t$. Subtracting $B(0)$ replaces
\begin{equation}
  \frac{B(q^2)}{q^2}\longrightarrow\frac{B(q^2)-B(0)}{q^2}.
\end{equation}
Here $B(0)$ removes the ultraviolet pole independent of momentum, while
$B(q^2)-B(0)=\cO(q^2)$ cancels the soft and collinear singularity at $q^2=0$.
Lifting the massless triangle multiplied by $B(0)$ onto the two-loop simplex
eliminates both divergences at once and leaves a single finite four-dimensional
integral (Supplemental Material).

In gauge theories, soft singularities factorize similarly in Schwinger
parameters~\cite{Figueiredo:2025txe,Anastasiou:2018rib,Anastasiou:2020sdt},
extending the same local boundary subtraction beyond scalar integrals.

\section*{Physical Applications}

\emph{Analytic benchmarks.}---We test direct four-dimensional Schwinger-parameter
integration across the Euclidean and physical regions against independent
benchmarks in Table~\ref{tab:benchmarks}. The four-dimensional scalar integrals
match the reference values in a few seconds, and the two-loop $T_F C_F$ QCD form
factor of $gg\to H$~\cite{Harlander:2005rq,Aglietti:2006tp,Anastasiou:2006hc}
agrees across the $4m_t^2$ threshold in about a minute.

\begin{table*}[t]
\caption{Direct four-dimensional benchmarks against independent references,
with $s=(p_1+p_2)^2$, $t=(p_1-p_3)^2$, $m_t=1$ for the two-loop triangle, and
$\mathrm{Rel.\ Diff.}=|\text{num}-\text{ref}|/|\text{ref}|$. For $gg\to H$,
$\cM_2/\cM_1$ is the ratio of the two-loop ($T_F C_F$) to one-loop ($T_F$)
amplitude, renormalized on shell at fixed $\alpha_s$. The two-loop triangle
reference is evaluated via a dispersive integral (Supplemental Material).}
\label{tab:benchmarks}
\begin{ruledtabular}
\footnotesize
\renewcommand{\arraystretch}{1.10}
\begin{tabular}{llccc}
Integral & Kinematics & Result & Reference & Rel.\ Diff. \\
\hline
$L=1$, infrared-subtracted box
& $s=13.7,\;t=-0.45$
& $+1.8926838 - 3.4813876\,\ii$
& $+1.8926840 - 3.4813877\,\ii$~\cite{Bern:1993kr}
& $4.9\times 10^{-8}$ \\
$L=2$, two-loop subtracted triangle
& $s=-1.5\,m_t^2$
& $-0.574398363059$
& $-0.574398363062$
& $4.4\times 10^{-12}$ \\
$L=2$, two-loop subtracted triangle
& $s=+5.0\,m_t^2$
& $-0.31122433 - 0.43203892\,\ii$
& $-0.31122434 - 0.43203890\,\ii$
& $2.4\times 10^{-8}$ \\
$L=2$, $gg\to H$ ($\cM_2/\cM_1$)
& $s=0.01\,m_t^2$
& $-2.9914637 + 0.0000002\,\ii$
& $-2.9914637$~\cite{Aglietti:2006tp,Anastasiou:2006hc}
& $6.4\times 10^{-8}$ \\
$L=2$, $gg\to H$ ($\cM_2/\cM_1$)
& $s=9.00\,m_t^2$
& $-0.406889 + 12.431470\,\ii$
& $-0.406885 + 12.431407\,\ii$~\cite{Aglietti:2006tp,Anastasiou:2006hc}
& $5.1\times 10^{-6}$ \\
\end{tabular}
\end{ruledtabular}
\end{table*}

\begin{figure*}[t]
\centering
\begin{tikzpicture}[scale=0.84, every node/.style={transform shape}]
  % (a) 2-loop five-point diagram (gt^3)
  \begin{scope}[shift={(0,0)}]
    \draw[thick] (-1.0,0.85) -- (0.5,0.85) -- (1.0,0.0) -- (0.5,-0.85) -- (-1.0,-0.85) -- cycle;
    \draw[decorate, decoration={snake, amplitude=1.3pt, segment length=3.8pt}, blue!70!black, thick] (-0.25,0.85) -- (-0.25,-0.85);
    \draw[decorate, decoration={snake, amplitude=1.4pt, segment length=4pt}] (-1.85,0.85) -- (-1.0,0.85);
    \draw[decorate, decoration={snake, amplitude=1.4pt, segment length=4pt}] (-1.85,-0.85) -- (-1.0,-0.85);
    \draw[dashed, thick] (0.5,0.85) -- (1.45,0.95);
    \draw[dashed, thick] (1.0,0.0) -- (1.75,0.0);
    \draw[dashed, thick] (0.5,-0.85) -- (1.45,-0.95);
    \node at (-2.05,0.85) {$g$};
    \node at (-2.05,-0.85) {$g$};
    \node at (1.68,0.95) {$H$};
    \node at (1.98,0.0) {$H$};
    \node at (1.68,-0.95) {$H$};
    \node at (0.35,0.0) {$m_t$};
    \node at (-0.1,-1.38) {(a) Five-point top loop ($g_t^3$)};
  \end{scope}

  % (b) 2-loop Yukawa vertex subdivergence
  \begin{scope}[shift={(5.3,0)}]
    \draw[thick] (-1.0,0.85) -- (0.5,0.85) -- (1.0,0.0) -- (0.5,-0.85) -- (-1.0,-0.85) -- cycle;
    \draw[decorate, decoration={snake, amplitude=1.2pt, segment length=3.5pt}, red!70!black, thick] (0.02,0.85) to[bend right=28] (0.78,0.37);
    \draw[decorate, decoration={snake, amplitude=1.4pt, segment length=4pt}] (-1.85,0.85) -- (-1.0,0.85);
    \draw[decorate, decoration={snake, amplitude=1.4pt, segment length=4pt}] (-1.85,-0.85) -- (-1.0,-0.85);
    \draw[dashed, thick] (0.5,0.85) -- (1.45,0.95);
    \draw[dashed, thick] (1.0,0.0) -- (1.75,0.0);
    \draw[dashed, thick] (0.5,-0.85) -- (1.45,-0.95);
    \node at (0.20,0.22) {$\gamma$};
    \node at (-0.35,-0.05) {$m_t$};
    \node at (-0.1,-1.38) {(b) Yukawa vertex subdivergence};
  \end{scope}

  % (c) Quartic Higgs vertex diagram
  \begin{scope}[shift={(10.6,0)}]
    \draw[thick] (-1.0,0.8) -- (0.35,0.0) -- (-1.0,-0.8) -- cycle;
    \draw[decorate, decoration={snake, amplitude=1.2pt, segment length=3.5pt}, blue!70!black, thick] (-1.0,0.45) -- (-0.32,0.4);
    \draw[decorate, decoration={snake, amplitude=1.4pt, segment length=4pt}] (-1.85,0.8) -- (-1.0,0.8);
    \draw[decorate, decoration={snake, amplitude=1.4pt, segment length=4pt}] (-1.85,-0.8) -- (-1.0,-0.8);
    \draw[dashed, thick] (0.35,0.0) -- (1.05,0.0);
    \draw[dashed, thick] (1.05,0.0) -- (1.75,0.85);
    \draw[dashed, thick] (1.05,0.0) -- (1.85,0.0);
    \draw[dashed, thick] (1.05,0.0) -- (1.75,-0.85);
    \filldraw[black] (1.05,0.0) circle (1.6pt);
    \node at (1.05,-0.35) {$\lambda_4$};
    \node at (-0.55,-0.05) {$m_t$};
    \node at (-0.0,-1.38) {(c) Quartic Higgs vertex ($g_t\lambda_4$)};
  \end{scope}
\end{tikzpicture}
\caption{Representative two-loop $T_F C_F$ QCD diagrams for
$g(p_1)+g(p_2)\to H(p_3)+H(p_4)+H(p_5)$, with the internal gluon shown in blue
and the divergent subgraph $\gamma$ in red.}
\label{fig:diagrams}
\end{figure*}
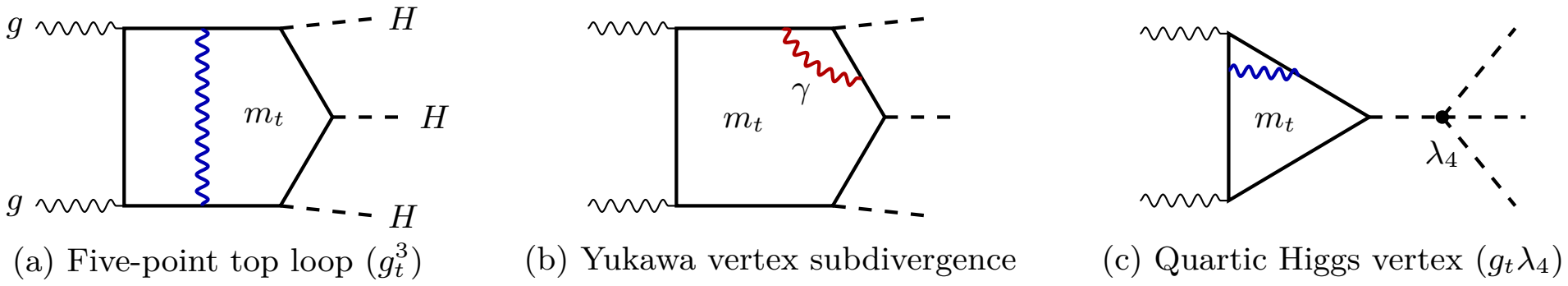

\emph{Triple-Higgs production.}---Triple-Higgs production in gluon fusion,
\begin{equation}
  g(p_1)+g(p_2)\to H(p_3)+H(p_4)+H(p_5),
\end{equation}
probes both the trilinear and quartic Higgs
self-couplings~\cite{Plehn:2005nk,Maltoni:2014eza,Papaefstathiou:2015paa,deFlorian:2019app}. Since
$3m_H>2m_t$, the entire physical scattering region lies above the top-quark
pair threshold, where the heavy-top expansion breaks down. Precision
predictions therefore require two-loop five-point amplitudes with full
top-quark and Higgs mass dependence.

We compute the complete two-loop $T_F C_F$ QCD contribution to this process,
comprising $588$ diagrams across the four gauge-invariant combinations $g_t^3$,
$g_t^2\lambda_3$, $g_t\lambda_3^2$, and $g_t\lambda_4$ (Fig.~\ref{fig:diagrams}).
Here $g_t$ is the top-Yukawa coupling and $\lambda_3,\lambda_4$ are the Higgs
self-couplings. The one-loop amplitude is known~\cite{Campbell:2025llb,Xu:2026pnn},
and the two-loop $g_t\lambda_3^2$ and $g_t\lambda_4$ terms match
$gg\to H^*$~\cite{Aglietti:2006tp,Anastasiou:2006hc}. The two-loop $g_t^3$ and
$g_t^2\lambda_3$ amplitudes are new.

Because the virtual gluon attaches only to the massive top-quark loop, the
$T_F C_F$ contribution is free of infrared singularities
(Appendix~\ref{app:integrability}). All divergences are therefore ultraviolet:
subtracting the quark self-energy, quark-gluon vertex, and top-Yukawa
subdivergences via Eq.~\eqref{eq:uv-sub} together with the on-shell top-quark
mass and Yukawa counterterms~\cite{Gray:1990yh} renders the amplitude finite.
Since no renormalization of $\alpha_s$ enters at this order and $\delta Z_2$
cancels around the closed top-quark loop, the result is independent of $\mu$
at fixed $\alpha_s$ (Supplemental Material).

Factoring out the color and coupling prefactors, we write the $L$-loop
amplitude as
\begin{align}
  \cA_{ab}^{(L),\mu\nu}
  ={}&\left(\frac{g_s^2}{16\pi^2}\right)^{\!L}T_F C_F^{L-1}\delta_{ab}
  \nonumber\\
  &\times\Big[g_t^3\,\cM_L^{\mu\nu}(g_t^3)
  +g_t^2\lambda_3\,\cM_L^{\mu\nu}(g_t^2\lambda_3)\nonumber\\
  &\quad\;+g_t\lambda_3^2\,\cM_L^{\mu\nu}(g_t\lambda_3^2)
  +g_t\lambda_4\,\cM_L^{\mu\nu}(g_t\lambda_4)\Big],
  \label{eq:gghhh-strip}
\end{align}
where $a,b$ are gluon color indices.
Projecting onto physical gluon helicities
$h_1,h_2\in\{+,-\}$ gives
\begin{equation}
  \cM_L^{h_1 h_2}
  =\varepsilon_{h_1,\mu}(p_1)\varepsilon_{h_2,\nu}(p_2)\cM_L^{\mu\nu}.
  \label{eq:gghhh-helicity}
\end{equation}
For diagrams with an overall two-loop ultraviolet
divergence, subtracting vanishing loop-momentum total derivatives removes these
poles before integration (Appendix~\ref{app:gauss}). Although the Ward
identities for the external gluons can likewise be enforced before integration,
we retain all sixteen Lorentz components $\cM_2^{\mu\nu}$ directly in four
dimensions so that they provide an independent check of the previously unknown
$g_t^3$ and $g_t^2\lambda_3$ amplitudes. Table~\ref{tab:gghhh} lists the results at
$\sqrt{s}=3m_t\approx 519\,\mathrm{GeV}$ and $m_H^2/m_t^2=12/23$ ($m_t=1$),
evaluated in $57\,\mathrm{min}$ on eight CPU threads. All four combinations
satisfy the gluon Ward identities, supplemented by renormalization-scale and
permutation checks in the Supplemental Material.

\begin{table*}[t]
\caption{Same-helicity amplitudes $\cM_1^{++}$ and
$\cM_2^{++}$ for $gg\to HHH$ across all four $T_F C_F$ combinations at
$\sqrt{s}=3m_t$ and $m_H^2/m_t^2=12/23$ ($m_t=1$), renormalized on shell at fixed
$\alpha_s$ (kinematics and polarization vectors in Supplemental Material). Parentheses indicate the
integration uncertainty in the final digits. The Ward-identity check gives the
largest normalized violation of $p_{1\mu}\cM_L^{\mu\nu}=0$ and
$\cM_L^{\mu\nu}p_{2\nu}=0$ from the sixteen tensor components (Supplemental
Material). Runtimes use eight CPU threads and fermion-loop charge conjugation.}
\label{tab:gghhh}
\begin{ruledtabular}
\footnotesize
\renewcommand{\arraystretch}{1.22}
\begin{tabular}{lccccc}
\rule[-1.2ex]{0pt}{3.6ex}Coupling & Diagrams & $\cM_1^{++}$ & $\cM_2^{++}$
& Ward-identity check & Runtime \\
\hline
\rule{0pt}{2.6ex}$g_t^3$
& $360$
& $-14.870 + 49.366\,\ii$
& $-886.13(21) - 169.67(19)\,\ii$
& $5.1\times 10^{-4}$
& $51.0\,\mathrm{min}$ \\
$g_t^2\lambda_3$
& $180$
& $-5.945 - 23.620\,\ii$
& $+391.04(9) - 102.46(8)\,\ii$
& $3.1\times 10^{-4}$
& $3.6\,\mathrm{min}$ \\
$g_t\lambda_3^2$
& $36$
& $+1.763 + 1.596\,\ii$
& $-20.5539(5) + 21.2709(2)\,\ii$
& $3.0\times 10^{-6}$
& $1.2\,\mathrm{min}$ \\
$g_t\lambda_4$
& $12$
& $+1.751 + 1.585\,\ii$
& $-20.4164(5) + 21.1286(2)\,\ii$
& $3.3\times 10^{-6}$
& $1.2\,\mathrm{min}$ \\
\end{tabular}
\end{ruledtabular}
\end{table*}

In the heavy-top limit ($m_t^2\gg s,m_H^2$), the five-point $g_t^3$ amplitude
reproduces $\cM_2^{++}/\cM_1^{++}\to -3$, the QCD correction to the local
Higgs-gluon
interaction~\cite{Shifman:1979eb,Djouadi:1991tka,Kniehl:1995tn,Spira:1995rr}.
By contrast, at $\sqrt{s}=3m_t$ above the $2m_t$ threshold, Table~\ref{tab:gghhh}
gives $\cM_2^{++}/\cM_1^{++}\approx 1.8+17.4\,\ii$, showing large mass effects
and an imaginary part absent in the heavy-top limit.

\section*{Summary and Outlook}

Gauge cancellations, ultraviolet renormalization, and infrared subtraction share
a single geometric origin on the boundaries of Schwinger-parameter space.
Poles cancel pointwise on common simplices, while finite
$\epsilon\times(1/\epsilon)$ terms from dimensional regularization are fixed
analytically on the boundary. Renormalized multiloop QCD amplitudes thus reduce
directly to finite four-dimensional integrals. We demonstrate this for the
complete $588$-diagram $T_F C_F$ contribution to $gg\to HHH$ on a personal
laptop.

This shows that the computational bottleneck of multiloop amplitudes need not
be intrinsic to perturbative quantum field theory, but an artifact of
representation. Once unphysical poles are removed on the boundary, only the
finite four-dimensional physics remains. Extending these boundary relations to
overlapping ultraviolet and general non-Abelian infrared singularities opens
both a geometric formulation of renormalized scattering amplitudes and direct
phenomenological access to higher-loop multiscale processes with exact mass
dependence.

\section*{Acknowledgments}

Yingxuan Xu is supported
by the Deutsche Forschungsgemeinschaft (DFG, German Research Foundation) under
grant 396021762---TRR~257.

\section*{AI Use Disclosure}

During this work, the author used Claude Opus 5.5 (Anthropic) to assist with
coding, refactoring, and debugging of the numerical and symbolic software. The
author designed the mathematical framework and algorithms, directed all
implementation tasks, independently verified the code and numerical results,
and takes full responsibility for the content of the manuscript.

\appendix
\setcounter{secnumdepth}{1}

\section{Schwinger-Parameter Representation and Finite Boundary Terms}
\label{app:gauss}

Consider an $L$-loop graph $G$ with $E_G$ internal lines, where line $e$ has
mass $m_e$ and carries momentum $q_e(\ell)=\sum_{a=1}^L c_{ea}\ell_a+k_e$
with $c_{ea}\in\{0,\pm 1\}$ and $k_e$ formed from external momenta. Writing every
propagator as
\begin{equation}
  \frac{1}{q_e^2-m_e^2+\ii 0}
  =-\ii\int_0^\infty\!\dd t_e\,\ee^{\ii t_e(q_e^2-m_e^2+\ii 0)}
\end{equation}
and setting $t_e=\tau\alpha_e$ with $\tau=\sum_{e=1}^{E_G}t_e$ converts
$\prod_{e=1}^{E_G}\dd t_e$ into $\tau^{E_G-1}\dd\tau\,\dd\mu_G(\alpha)$. Grouping
the quadratic and linear terms in the loop momenta defines the symmetric matrix
$M$ and vector $B$:
\begin{equation}
  M_{ab}(\alpha)=\sum_{e=1}^{E_G}\alpha_e c_{ea}c_{eb},
  \qquad
  B_a(\alpha)=\sum_{e=1}^{E_G}\alpha_e c_{ea}k_e.
\end{equation}
Completing the square in Eq.~\eqref{eq:complete-square} gives
\begin{align}
  \ell_a^*(\alpha)&=-\sum_{b=1}^L (M^{-1})_{ab}B_b(\alpha),
  \quad
  U_G(\alpha)=\det M(\alpha),\nonumber\\
  \Phi_G(\alpha)&=-\sum_{e=1}^{E_G}\alpha_e\big[q_e(\ell^*(\alpha))^2-m_e^2\big].
  \label{eq:app-symanzik}
\end{align}

A diagram with numerator $\cN_G(\ell)$ and loop measure
$\prod_{a=1}^L(\mu^2\ee^{\gamma_E})^\epsilon\dd^D\ell_a/(\ii\pi^{D/2})$ in
$D=4-2\epsilon$ dimensions evaluates to the simplex integral
$\int_{\Delta_G}\dd\mu_G(\alpha)\,\widehat{\cG}_G[\cN_G](\alpha;\epsilon)$.
Shifting $\ell_a=\ell_a^*(\alpha)+\xi_a$ and rotating $\tau=-\ii\tau_E$ ($\tau_E>0$)
together with the Wick rotation $\xi_a^0=\ii\xi_{a,E}^0$ turns the exponential
in the Euclidean region ($\Phi_G>0$) into
$\exp\!\big[-\tau_E\big(\sum_{a,b}\xi_{a,E}\!\cdot\!\xi_{b,E}M_{ab}+\Phi_G\big)\big]$,
with $\dd^D\xi_a/(\ii\pi^{D/2})=\dd^D\xi_{a,E}/\pi^{D/2}$ and
$(-\ii)^{E_G}\tau^{E_G-1}\dd\tau=(-1)^{E_G}\tau_E^{E_G-1}\dd\tau_E$. Gaussian
integration over $\xi_{1,E},\dots,\xi_{L,E}$ produces $(\tau_E^L U_G)^{-D/2}$
and contracts pairs of $\xi_a$ via $-\frac{1}{2}g^{\mu\nu}(\tau_E M)^{-1}_{ab}$;
integrating over $\tau_E\in(0,\infty)$ then gives
\begin{align}
  \widehat{\cG}_G[\cN_G](\alpha;\epsilon)
  ={}&(-1)^{E_G}\big(\mu^2\ee^{\gamma_E}\big)^{L\epsilon}U_G(\alpha)^{-2+\epsilon}
  \nonumber\\
  &\times\sum_{k=0}^{\lfloor R/2\rfloor}\Gamma(a_k+L\epsilon)\,
  W_{k,G}[\cN_G](\alpha;D)\nonumber\\
  &\times[\Phi_G(\alpha)-\ii 0]^{-a_k-L\epsilon},
  \label{eq:app-density}
\end{align}
where $a_k=E_G-2L-k$ and $R$ is the loop-momentum degree of $\cN_G(\ell)$.
Here $W_{k,G}$ collects all $k$-pair Wick contractions of $\cN_G(\ell^*+\xi)$:
\begin{align}
  W_{k,G}[\cN_G](\alpha;D)
  ={}&\frac{(-1/4)^k}{k!}\!\left[\sum_{a,b=1}^L (M^{-1})_{ab}\,
  \frac{\partial}{\partial\xi_a}\!\cdot\!\frac{\partial}{\partial\xi_b}\right]^k
  \nonumber\\
  &\times\cN_G\big(\ell^*(\alpha)+\xi\big)\bigg|_{\xi=0}.
  \label{eq:app-wick}
\end{align}

To derive Eq.~\eqref{eq:uv-factorization} for an $h$-loop subgraph
$\gamma\subset G$, we choose the first $h$ loop momenta $\ell_1,\dots,\ell_h$
to circulate entirely inside $\gamma$, so lines outside $\gamma$ carry only the
remaining $L-h$ loop momenta $\ell_{h+1},\dots,\ell_L$ of $G/\gamma$
($c_{ja}=0$ for $j\notin\gamma$ and $a\le h$). Under $\alpha_i=\rho y_i$
($i\in\gamma$) and $\alpha_j=(1-\rho)z_j$ ($j\notin\gamma$), only lines in
$\gamma$ contribute to the first $h$ rows and columns of $M$ and to
$B_{1,\dots,h}$, whereas lines outside $\gamma$ give $(1-\rho)M_{G/\gamma}(z)$
and $(1-\rho)B_{G/\gamma}(z)$ in the remaining blocks. The matrix $M$
therefore takes the block form
\[
  M(\alpha)=
  \begin{pmatrix}
    \rho M_\gamma(y) & \rho C(y) \\
    \rho C(y)^{\mathsf{T}} & (1-\rho)M_{G/\gamma}(z)+\rho D(y)
  \end{pmatrix},
\]
where $C(y)$ and $D(y)$ depend only on $\gamma$. Factoring $\rho$ out of the
first $h$ rows gives $U_G=\rho^h(1-\rho)^{L-h}U_\gamma(y)U_{G/\gamma}(z)+\cO(\rho^{h+1})$
in Eq.~\eqref{eq:uv-factorization}. For small $\rho$, the upper-left block of
$M^{-1}$ is $\rho^{-1}M_\gamma(y)^{-1}+\cO(1)$, with off-diagonal blocks
of $\cO(1)$, and a lower-right block $(1-\rho)^{-1}M_{G/\gamma}(z)^{-1}+\cO(\rho)$.
Together with $B_{1,\dots,h}=\cO(\rho)$ and
$B_{h+1,\dots,L}=(1-\rho)B_{G/\gamma}(z)+\cO(\rho)$, the stationary loop
momenta $\ell^*=-M^{-1}B$ keep $\ell_{1,\dots,h}^*=\cO(1)$ finite and reduce
$\ell_{h+1,\dots,L}^*$ to $\ell_{G/\gamma}^*(z)+\cO(\rho)$ independent of $y$.
Because $q_j$ ($j\notin\gamma$) depends only on $\ell_{h+1,\dots,L}^*$ while
$\alpha_i=\cO(\rho)$ on $\gamma$, Eq.~\eqref{eq:app-symanzik} reduces $\Phi_G$
to $(1-\rho)\Phi_{G/\gamma}(z)+\cO(\rho)$.

We now specialize to a two-loop diagram ($L=2$) containing a one-loop
ultraviolet subdivergence $\gamma$ ($h=1$, $U_\gamma(y)=\sum_{i\in\gamma}y_i=1$)
of $E_\gamma$ lines. As $\rho\to 0$, $(M^{-1})_{11}\sim\rho^{-1}$, whereas
$(M^{-1})_{12}$ and $(M^{-1})_{22}$ remain $\cO(1)$. In Eq.~\eqref{eq:app-wick},
only internal Wick contractions $\partial_{\xi_1}\!\cdot\!\partial_{\xi_1}$
therefore contribute factors of $\rho^{-1}$. A one-loop vertex ($E_\gamma=3$, containing two fermion propagators
and quadratic in $\ell_1$) allows at most one internal contraction, while a
quark self-energy ($E_\gamma=2$, containing one fermion propagator and linear in
$\ell_1$) allows none; in both cases the leading small-$\rho$ term has
$E_\gamma-2$ internal contractions and scales as $\rho^{-(E_\gamma-2)}$.
Writing $\dd\mu_G(\alpha)=\rho^{E_\gamma-1}(1-\rho)^{E_G-E_\gamma-1}\dd\rho\,\dd\mu_\gamma(y)\,\dd\mu_{G/\gamma}(z)$
and combining the Jacobian with $U_G^{-2+\epsilon}\sim\rho^{-2+\epsilon}$ and
these contractions gives
\begin{equation}
  \rho^{E_\gamma-1}\times\rho^{-2+\epsilon}\times\rho^{-(E_\gamma-2)}
  =\rho^{-1+\epsilon},
\end{equation}
reproducing Eq.~\eqref{eq:uv-sub} with
$f(\rho,y,z;\epsilon)=\rho^{E_\gamma-\epsilon}(1-\rho)^{E_G-E_\gamma-1}\widehat{\cG}_G$.

Let $f_k$ denote the contribution to $f$ with $k$ Wick contractions. At
$\rho=0$, the $\epsilon$ dependence of $f_k(0,y,z;\epsilon)$ arises from
$(\mu^2\ee^{\gamma_E})^{2\epsilon}$, $U_{G/\gamma}(z)^\epsilon$,
$\Gamma(a_k+2\epsilon)$, $(\Phi_{G/\gamma}(z)-\ii 0)^{-a_k-2\epsilon}$, and the
explicit factors of $D=4-2\epsilon$ in the Dirac traces and Wick contractions
$W_{k,G}(\alpha;D)$. Differentiating at $\epsilon=0$ gives, for
$a_k\ge 1$,
\begin{align}
  f_\epsilon'(0,y,z;0)
  ={}&\sum_k f_k(0,y,z;0)\,\Big[2\ln\mu^2+2\gamma_E+2\psi(a_k)\nonumber\\
  &\quad+\ln U_{G/\gamma}(z)-2\ln\big(\Phi_{G/\gamma}(z)-\ii 0\big)\Big]\nonumber\\
  &-2\,\partial_D f(0,y,z;0)\big|_{D=4},
  \label{eq:app-restoration}
\end{align}
where $\psi(a)=\Gamma'(a)/\Gamma(a)$ and $\partial_D$ differentiates only the
explicit $D$ dependence entering through the Dirac algebra and $W_{k,G}$ in
Eq.~\eqref{eq:app-density} at $D=4$. This boundary term reproduces all finite $\epsilon\times(1/\epsilon)$
contributions directly on $\Delta_{G/\gamma}$ without separate finite
counterterms~\cite{Draggiotis:2009yb,Pozzorini:2020hkx}, while the $\ln\mu^2$
terms cancel across the sum of vertex and self-energy boundaries around each
closed fermion loop (Supplemental Material).

In the closed top-quark loop diagrams of $gg\to H$ and $gg\to HHH$ with at most
seven propagators ($E_G\le 7$), terms with $a_k=0$ ($k=E_G-4$ at $L=2$) can also
leave an overall two-loop ultraviolet pole. At zero external momenta, the
identity
$(\not{q}-m_t)^{-1}\gamma^\mu(\not{q}-m_t)^{-1}=-\partial_{q_\mu}(\not{q}-m_t)^{-1}$
turns the sum over external-gluon insertions on a given closed-loop topology
into a total loop-momentum derivative whose $D$-dimensional integral vanishes
identically. Because $k=E_G-4$ contractions leave at most one uncontracted
momentum out of $E_G-1$ fermion propagators, whose Dirac trace with the four
vector vertices vanishes, $W_{k,G}$ at $a_k=0$ is independent of the external
momenta. Subtracting each diagram's zero-momentum value (evaluated at
$\Phi_0=\Phi_G|_{p=0}$) therefore removes every $a_k=0$ pole before integration
while preserving all sixteen tensor components of $\cM_2^{\mu\nu}$ for
independent Ward-identity checks (the extension to quadratic order in shifted
Higgs momenta and to diagrams with both an overall divergence and a
subdivergence is given in the Supplemental Material).

\section{Contour Deformation for Ultraviolet Subtraction}
\label{app:contour}

In the physical scattering region, $\Phi_G(\alpha)$ vanishes along threshold
surfaces inside $\Delta_G$~\cite{Landau:1959fi}. To satisfy the Feynman
$-\ii 0$ prescription while preserving Eq.~\eqref{eq:uv-sub} at $\rho=0$, we
deform the simplex coordinates using smooth nonnegative functions $w_e(\rho)$:
\begin{equation}
  \tilde{\alpha}_e(\alpha)
  =\alpha_e\!\left[1-\ii\eta\,
  \frac{w_e(\rho)\big(g_e(\alpha)-\bar{g}_w(\alpha)\big)}{Q_w(\alpha)}\right],
  \label{eq:app-deform}
\end{equation}
where $g_e=\partial\Phi_G/\partial\alpha_e$, $Q_w(\alpha)>0$ is a smooth
function of mass dimension $2$, and $\eta>0$ is a dimensionless parameter.
Defining $\bar{g}_w=(\sum_e w_e\alpha_e g_e)/(\sum_e w_e\alpha_e)$ guarantees
$\sum_e\tilde{\alpha}_e=1$.

Expanding $\Phi_G(\tilde{\alpha})$ to first order in $\eta$ and using
$\sum_e w_e\alpha_e(g_e-\bar{g}_w)=0$ gives
\begin{equation}
  \operatorname{Im}\Phi_G(\tilde{\alpha})
  =-\eta\sum_{e=1}^{E_G}\frac{w_e(\rho)\alpha_e}{Q_w(\alpha)}
  \big(g_e-\bar{g}_w\big)^2+\cO(\eta^2).
  \label{eq:app-causal}
\end{equation}
Each term in the sum is nonnegative, so $\operatorname{Im}\Phi_G<0$ where
$\Phi_G=0$ away from Landau pinches for sufficiently small $\eta>0$, provided
$w_e(\rho)>0$ in the interior of $\Delta_G$.

For a divergent subgraph $\gamma\subset G$, choosing smooth functions
$w_e(\rho)$ with $w_i(\rho)=\cO(\rho)$ as $\rho\to 0$ for $i\in\gamma$,
$w_j(\rho)\to 1$ for $j\notin\gamma$, and $Q_w(\alpha)\to Q_{G/\gamma}(z)$
yields $\tilde{\rho}=\rho+\cO(\rho^2)$ and $\tilde{y}=y+\cO(\rho)$ under
$\tilde{\alpha}_i=\tilde{\rho}\tilde{y}_i$ ($i\in\gamma$) and
$\tilde{\alpha}_j=(1-\tilde{\rho})\tilde{z}_j$ ($j\notin\gamma$). Since
$\Phi_G$ is homogeneous of degree one and approaches
$(1-\rho)\Phi_{G/\gamma}(z)+\cO(\rho)$, the derivatives $g_j$ ($j\notin\gamma$)
reduce to $\partial\Phi_{G/\gamma}/\partial z_j$ as $\rho\to 0$, while
$\bar{g}_w\to\sum_{j\notin\gamma}z_j\,\partial\Phi_{G/\gamma}/\partial z_j=\Phi_{G/\gamma}$
by Euler's theorem; hence $\tilde{z}$ reduces to the deformed contour of
$G/\gamma$ independent of $y$. At $\rho=0$, the Jacobian matrix
$\partial(\tilde{\rho},\tilde{y},\tilde{z})/\partial(\rho,y,z)$ is therefore
block lower-triangular with diagonal blocks
$(1,I,\partial\tilde{z}_{G/\gamma}/\partial z)$, so the boundary integral in
Eq.~\eqref{eq:uv-sub} is evaluated on the deformed contour of $G/\gamma$. In
the two-loop QCD diagrams considered here, an internal gluon with parameter
$\alpha_g$ divides the top-quark loop into two segments with parameter sums
$T_1$ and $T_2$, forming two one-loop subgraphs $\gamma_a$ with parameter sums
$\rho_a=\alpha_g+T_a$ ($a=1,2$); setting $w_e=\rho_a$ on segment~$a$ and
$w_g=\rho_1\rho_2$ on the internal gluon satisfies $w_i=\cO(\rho_a)$ as
$\rho_a\to 0$ and $w_j=\rho_{3-a}\to 1$ on $G/\gamma_a$ simultaneously.

\section{Finiteness at the Massless-Gluon Boundary}
\label{app:integrability}

Although the two-loop $T_F C_F$ amplitudes are free of infrared divergences,
individual factors in Eq.~\eqref{eq:app-density} ($U_G^{-2}$, $M^{-1}$, and
$\Phi_G^{-a_k}$) diverge when the Schwinger parameters of the massive top-quark
lines become small compared with the Schwinger parameter $t_g$ of the massless
internal gluon. To verify integrability directly in four dimensions, we group
the internal lines of each diagram into three chains $r\in\{0,1,2\}$ carrying
loop momenta $\ell_1$, $\ell_2$, and $\ell_1-\ell_2$, with $n_r\ge 1$ lines and
parameter sums $T_r$~\cite{Hepp:1966eg}.

Since $U_G(T)=T_0 T_1+T_1 T_2+T_2 T_0$, $U_G(\alpha)$ vanishes only when two
chains become small compared with the third, $T_{\sigma(1)},T_{\sigma(2)}\ll T_{\sigma(0)}$
for some permutation $\sigma$ of $\{0,1,2\}$. Whenever the dominant chain
$\sigma(0)$ is one of the massive top-quark chains, the two shrinking chains
form a one-loop subgraph $\gamma$ containing the internal gluon and the
complementary top-quark segment, with parameter sum $\rho$. For $E_\gamma\le 3$,
its $\rho\to 0$ ultraviolet singularity is subtracted by Eq.~\eqref{eq:uv-sub};
for $E_\gamma\ge 4$, $\gamma$ is ultraviolet finite and integrable at $\rho=0$.
Denoting the single massless gluon chain by $T_g$ ($n_g=1$), the only potentially
singular boundary left in four dimensions is therefore the sector
$T_g\ge T_{\sigma(1)}\ge T_{\sigma(2)}$.

Routing $\ell_1$ through the gluon ($k_g=0$), $\ell_2$ through chain
$\sigma(1)$, and $\ell_1-\ell_2$ through chain $\sigma(2)$, we set $T=T_g$ and
parametrize $(T_g,T_{\sigma(1)},T_{\sigma(2)})=T(1,v_2,v_1 v_2)$ with
$v_1,v_2\in[0,1]$ and $\tau=T(1+v_2+v_1 v_2)$. Writing $\alpha_e=S_1 x_e$ on chain $\sigma(1)$
($\sum x_e=1$) and $\alpha_e=S_2 y_e$ on chain $\sigma(2)$ ($\sum y_e=1$) with
$S_1=v_2/(1+v_2+v_1 v_2)$ and $S_2=v_1 S_1$, the simplex measure factorizes as
\[
  \dd\mu_G(\alpha)
  =\frac{v_2^{E_G-2}v_1^{n_{\sigma(2)}-1}}{(1+v_2+v_1 v_2)^{E_G}}\,
  \dd v_1\,\dd v_2\,\dd\mu_{\sigma(1)}(x)\,\dd\mu_{\sigma(2)}(y).
\]
In these variables, the Symanzik matrix reads
\[
  M(\alpha)=\frac{1}{1+v_2+v_1 v_2}
  \begin{pmatrix}
    1+v_1 v_2 & -v_1 v_2 \\
    -v_1 v_2 & v_2(1+v_1)
  \end{pmatrix},
\]
so $U_G(\alpha)=v_2 U_0/(1+v_2+v_1 v_2)^2\sim v_2$ with
$U_0=1+v_1+v_1 v_2\in[1,3]$, while $(M^{-1})_{11}\sim 1+v_1$,
$(M^{-1})_{12}\sim v_1$, and $(M^{-1})_{22}\sim v_2^{-1}$. Because external
momenta enter only on the massive top-quark chains $\sigma(1)$ and $\sigma(2)$,
Eq.~\eqref{eq:app-symanzik} gives $B_1=\cO(v_1 v_2)$ and $B_2=\cO(v_2)$, so
$\ell_1^*=\cO(v_1 v_2)$ and $\ell_2^*=\cO(1)$. On the massless gluon line,
$-\alpha_g q_g(\ell^*)^2=-\alpha_g(\ell_1^*)^2=\cO(v_1^2 v_2^2)$ vanishes faster
than $v_2$, whereas the top-quark lines carry nonzero mass $m_t$ and total
parameter sum $\cO(v_2)$; hence $\Phi_G\sim v_2$, with $\Phi_G/v_2$ reducing at
$v_2\to 0$ to a massive one-loop polynomial on chains $\sigma(1)$ and $\sigma(2)$
whose thresholds are regulated by the contour deformation of
Appendix~\ref{app:contour}.

Only contractions via $(M^{-1})_{22}\sim v_2^{-1}$ produce inverse powers of
$v_2$ in Eq.~\eqref{eq:app-wick}, so $W_{k,G}=\cO(v_2^{-k})$. In $D=4$, every $a_k\ge 1$ term of
Eq.~\eqref{eq:app-density} therefore scales as
\begin{equation}
  \underbrace{v_2^{-2}}_{U_G^{-2}}
  \underbrace{v_2^{-k}}_{W_{k,G}}
  \underbrace{v_2^{-(E_G-4-k)}}_{\Phi_G^{-(E_G-4-k)}}
  \underbrace{v_2^{E_G-2}}_{\text{Jacobian}}
  =v_2^0,
\end{equation}
and at $a_k=0$ ($k=E_G-4$) the inverse power of $\Phi_G$ is replaced by
$\ln\Phi_G\sim\ln v_2$, which is likewise integrable at $v_2=0$. Moreover,
$U_0\in[1,3]$ remains strictly positive as $v_1,v_2\to 0$ and
$v_1^{n_{\sigma(2)}-1}$ is nonsingular for $n_{\sigma(2)}\ge 1$. Because the
gluon lies inside every ultraviolet subgraph $\gamma$, the limit
$T_g\gg T_{\sigma(1)},T_{\sigma(2)}$ drives $\rho\to 1$ away from the
subtraction boundary $\rho=0$ while leaving only massive lines on $G/\gamma$,
so the subtracted four-dimensional integral is finite throughout $\Delta_G$.

\renewcommand{\bibfont}{\footnotesize}
\setlength{\bibsep}{0pt}
\bibliography{references}

\end{document}

\preprint{KA-TP-52-2026, P3H-26-118}

\title{Supplemental Material for ``Local Cancellations in Multiloop Amplitudes from Schwinger-Parameter Geometry''}

\author{Yingxuan Xu}
\email{yingxuan.xu@kit.edu}
\affiliation{Institute for Theoretical Physics, KIT, Wolfgang-Gaede-Stra{\ss}e 1, 76131 Karlsruhe, Germany}

\maketitle

\section{Conventions and Renormalization}
\label{sec:model}

\subsection{Lagrangian and amplitude conventions}
\label{subsec:lagrangian}

We evaluate $gg\to H$ and $gg\to HHH$ in QCD coupled to a top quark $t$ of mass
$m_t$ and a Higgs boson $H$ of mass $m_H$. The Lagrangian is
\begin{equation}
  \mathcal{L}
  = \bar{t}(\ii\gamma^\mu D_\mu - m_t)t
    - \frac{1}{4}G_{\mu\nu}^a G^{a,\mu\nu}
    + \frac{1}{2}(\partial_\mu H)(\partial^\mu H)
    - \frac{1}{2}m_H^2 H^2
    - g_t\,\bar{t}t\,H
    - \frac{\lambda_3}{3!}\,H^3
    - \frac{\lambda_4}{4!}\,H^4,
  \label{eq:sm-lagrangian}
\end{equation}
with $D_\mu = \partial_\mu - \ii g_s T^a G_\mu^a$. We work in Feynman gauge.
The tensor coefficients $\cM_L^{\mu\nu}$ in Eq.~(14) of the main Letter carry
mass dimension $-1$ for $g_t^3$ and $g_t\lambda_4$, $-2$ for $g_t^2\lambda_3$,
and $-3$ for $g_t\lambda_3^2$.

We use $g_{\mu\nu} = \mathrm{diag}(+1,-1,-1,-1)$, dimensional regularization in
$D = 4 - 2\epsilon$ dimensions with $\mathrm{Tr}(\mathbf{1}) = 4$, and
$\mathrm{SU}(3)$ generators normalized by $\mathrm{Tr}(T^a T^b) = T_F\delta^{ab}$
and $T^c T^c = C_F\mathbf{1}$ ($T_F = \frac{1}{2}$, $C_F = \frac{4}{3}$).
Incoming gluons carry momenta $p_1, p_2$ ($p_1^2 = p_2^2 = 0$), and outgoing
Higgs bosons carry momenta $p_j$ ($j\ge 3$, $p_j^2 = m_H^2$). We use the loop
measure
\begin{equation}
  \left(\frac{\mu^2\ee^{\gamma_E}}{4\pi}\right)^{\!\epsilon}
  \int\frac{\dd^D\ell_a}{(2\pi)^D}
  = \frac{\ii}{16\pi^2}
    \int\frac{(\mu^2\ee^{\gamma_E})^\epsilon\,\dd^D\ell_a}{\ii\pi^{D/2}},
  \label{eq:sm-measure}
\end{equation}
matching Eq.~(A4) of the main Letter. In the center-of-mass frame with
$p_{1,2} = \frac{\sqrt{s}}{2}(1,0,0,\pm 1)$, the gluon polarization vectors
entering Eq.~(15) of the main Letter are
\begin{equation}
  \varepsilon_\pm^\mu(p_1) = \frac{1}{\sqrt{2}}(0, 1, \pm\ii, 0),
  \qquad
  \varepsilon_\pm^\mu(p_2) = \frac{1}{\sqrt{2}}(0, 1, \mp\ii, 0).
  \label{eq:sm-polarizations}
\end{equation}
Relative to the one-loop amplitudes $\widehat{\cM}^{(1),h_1 h_2}$ of
Ref.~\cite{Xu:2026pnn}, Eq.~(14) of the main Letter factors out $T_F = \frac{1}{2}$
and Eq.~\eqref{eq:sm-polarizations} reverses the signs of $\varepsilon_+^\mu(p_1)$
and $\varepsilon_-^\mu(p_2)$, giving $\cM_1^{++} = -2\,\widehat{\cM}^{(1),++}$
and $\cM_1^{+-} = +2\,\widehat{\cM}^{(1),+-}$.

\subsection{On-shell renormalization and local ultraviolet cancellation}
\label{subsec:renorm}

We renormalize the top-quark mass and Yukawa coupling on shell at fixed
$\alpha_s$. Under Eq.~\eqref{eq:sm-measure}, the one-loop mass counterterm
is~\cite{Gray:1990yh}
\begin{equation}
  \frac{\delta m_t}{m_t}
  = -C_F\frac{\alpha_s}{4\pi}\!\left(\frac{\mu^2\ee^{\gamma_E}}{m_t^2}\right)^{\!\epsilon}
    \Gamma(1 + \epsilon)\!\left(\frac{3}{\epsilon} + 4\right) + \cO(\epsilon)
  = -C_F\frac{\alpha_s}{4\pi}\!\left[\frac{3}{\epsilon} + c_m + \cO(\epsilon)\right],
  \label{eq:sm-deltam}
\end{equation}
with $c_m = 4 - 3\ln(m_t^2/\mu^2)$ and $\delta g_t/g_t = \delta m_t/m_t$. No
three-gluon vertex correction enters at order $T_F C_F$, so the Abelian Ward
identity gives $\delta Z_1|_{C_F} = \delta Z_2$. On any closed top-quark loop
$G/\gamma$ with $n_t$ fermion propagators, two external gluon vertices, and
$n_H = n_t - 2$ Yukawa vertices, propagator and vertex insertions sum to
\begin{equation}
  (-n_t + 2 + n_H)\,\delta Z_2 = 0.
  \label{eq:sm-z2-cancel}
\end{equation}
Thus the infrared-divergent and finite parts of $\delta Z_2$ cancel identically
around every closed fermion loop, while subtracting its minimal ultraviolet pole
$[\delta Z_2]_{\mathrm{UV}} = -C_F\frac{\alpha_s}{4\pi}\frac{1}{\epsilon}$
cancels individual subdivergences locally on $\Delta_{G/\gamma}$.

In Feynman gauge, each three-line vertex correction ($E_\gamma = 3$) adds three
propagators, contributing $(-1)^3$ in Eq.~(A4), while
$\int_{\Delta_\gamma}\dd\mu_\gamma(y) = \frac{1}{2}$ and
$\int_0^1\dd\rho\,\rho^{-1+\epsilon} = \epsilon^{-1}$. From Eq.~(A5), the
internal contraction gives
$W_{1,G}[\gamma^\alpha\not{\xi}_1\not{\xi}_1\gamma_\alpha] = -D^2/(2\rho)$ for
the top-Yukawa vertex and $-\frac{(2-D)^2}{2\rho}\gamma^\mu$ for the
quark-gluon vertex; multiplying by $-\frac{1}{2\epsilon}$ yields, in units of
$C_F\alpha_s/(4\pi)$ relative to the tree vertex of $G/\gamma$,
$+\frac{D^2}{4\epsilon}\to+\frac{4}{\epsilon}$ and
$+\frac{(2-D)^2}{4\epsilon}\to+\frac{1}{\epsilon}$ at $D=4$, canceling
$[\delta Z_2 + \delta g_t/g_t]_{\mathrm{UV}}$ and $[\delta Z_2]_{\mathrm{UV}}$
pointwise on $\Delta_{G/\gamma}$. For the quark self-energy ($E_\gamma = 2$),
integrating over $\Delta_\gamma$ in Eq.~(A4) gives
$-\Sigma(q)|_{\mathrm{UV}} = \frac{C_F\alpha_s}{4\pi}\frac{1}{\epsilon}(\not{q}-4m_t)$
at $D = 4$, canceling $[\delta Z_2(\not{q}-m_t)-\delta m_t]_{\mathrm{UV}}$
pointwise on $\Delta_{G/\gamma}$. Together with the $(\mu^2\ee^{\gamma_E})^\epsilon$ measure of the reduced
one-loop integral, subtracting $[\delta Z_2]_{\mathrm{UV}}$ and
Eq.~\eqref{eq:sm-deltam} cancels one $\ln\mu^2$ from Eq.~(A7), leaving
$B_0\ln\mu^2 + B_{\mathrm{fin}}$ at each vertex boundary ($B_0 = 1$,
$B_{\mathrm{fin}} = -2$ for gluon vertices and $B_0 = 4$,
$B_{\mathrm{fin}} = -4 - c_m$ for Yukawa vertices, so each vertex contributes
$+\ln\mu^2$). Around every closed loop, these cancel the $-\ln\mu^2$ term
from each of the $n_t = n_H + 2$ renormalized self-energy insertions via
Eq.~\eqref{eq:sm-z2-cancel}, leaving the renormalized amplitude independent of
$\mu$ at fixed $\alpha_s$.

\section{Scalar Benchmark Integrals}
\label{sec:benchmarks}

\subsection{Massless infrared-subtracted scalar box}
\label{subsec:ir-box}

Setting $\alpha_1 = 0$ in $\Phi_{\mathrm{box}}(\alpha) = -s\alpha_1\alpha_3 - t\alpha_2\alpha_4$
gives the $t$-channel massless triangle
\begin{equation}
  I_{\mathrm{tri}}(t;\epsilon)
  = -\big(\mu^2\ee^{\gamma_E}\big)^\epsilon\Gamma(1+\epsilon)
    \int_{\Delta_{\mathrm{tri}}}\!\dd\mu_{\mathrm{tri}}(z)\,
    (-t z_1 z_3 - \ii 0)^{-1-\epsilon}.
  \label{eq:sm-tri-def}
\end{equation}
Substituting $(\alpha_2,\alpha_3,\alpha_4) = (1-\alpha_1)z$ and
$u = \alpha_1/(1-\alpha_1)\in(0,\infty)$ turns $\dd u\,\dd\mu_{\mathrm{tri}}(z)$
into $(1-\alpha_1)^{-4}\dd\mu_{\mathrm{box}}(\alpha)$ and
$-t z_1 z_3 - s z_2 u$ into $\Phi_{\mathrm{box}}(\alpha)/(1-\alpha_1)^2$.
Applying $\Gamma(2+\epsilon)\int_0^\infty\dd u\,B(A+Bu)^{-2-\epsilon} = \Gamma(1+\epsilon)A^{-1-\epsilon}$
with $A = -t z_1 z_3 - \ii 0$ and $B = -s z_2$ reproduces Eq.~(10) of the
main Letter:
\begin{equation}
  \frac{1}{s}\,I_{\mathrm{tri}}(t;\epsilon)
  = \big(\mu^2\ee^{\gamma_E}\big)^\epsilon\Gamma(2+\epsilon)
    \int_{\Delta_{\mathrm{box}}}\!\dd\mu_{\mathrm{box}}(\alpha)\,
    \frac{\alpha_3}{(1-\alpha_1)^{1-2\epsilon}}
    \big(\Phi_{\mathrm{box}}(\alpha) - \ii 0\big)^{-2-\epsilon}.
  \label{eq:sm-tri-embed}
\end{equation}
At $\epsilon = 0$, writing $1 = \sum_{k=1}^4\alpha_k$ and
$\alpha_k - \alpha_k/\bar{\alpha}_{k+2} = -\alpha_k\alpha_{k+2}/\bar{\alpha}_{k+2}$
($\bar{\alpha}_k = 1 - \alpha_k$, $\alpha_{k+4} = \alpha_k$) yields the
numerator in Eq.~(11) of the main Letter:
\begin{equation}
  1 - \sum_{k=1}^4\frac{\alpha_{k+2}}{\bar{\alpha}_k}
  = -\left[
      \alpha_1\alpha_3\big(\bar{\alpha}_1^{-1} + \bar{\alpha}_3^{-1}\big)
      + \alpha_2\alpha_4\big(\bar{\alpha}_2^{-1} + \bar{\alpha}_4^{-1}\big)
    \right],
  \label{eq:sm-box-num}
\end{equation}
which vanishes in all collinear limits ($\alpha_k = \alpha_{k+1} = 0$) and
remains bounded in each soft limit ($\alpha_k\to 1$, since
$\alpha_{k+2}\le\bar{\alpha}_k$), where the simplex measure keeps the
$\epsilon = 0$ integrand integrable. Replacing $\bar{\alpha}_k^{-1+2\epsilon}$ by $\bar{\alpha}_k^{-1}$ leaves
$(1-\bar{\alpha}_k^{2\epsilon})$ multiplying the $k$-th boundary term. Away from
$\alpha_k = 1$ ($\bar{\alpha}_k \ge \delta > 0$),
$1 - \bar{\alpha}_k^{2\epsilon} = \cO(\epsilon\alpha_k)$ suppresses all
collinear limits and the remaining soft limits; near $\bar{\alpha}_k = r \to 0$
in Euclidean kinematics ($-s,-t > 0$) with $\epsilon\in(-\frac{1}{4},0)$,
integrating $\Phi_{\mathrm{box}}^{-2-\epsilon}(\alpha_{k+2}/\bar{\alpha}_k)r^2$
over the remaining two parameters at fixed $r$ yields a radial integrand bounded by
$r^{-\epsilon}[1+\ln(1/r)]$, so multiplying by $(1 - r^{2\epsilon})$ leaves an
error $\cO\!\big(\int_0^{1/2}\dd r\,[1+\ln(1/r)](r^\epsilon-r^{-\epsilon})\big) = \cO(\epsilon)$
and no $\epsilon^0$ remainder survives in Eq.~(11)~\cite{Bern:1993kr}.

\subsection{Two-loop triangle with simultaneous ultraviolet and infrared poles}
\label{subsec:uv-ir-tri}

Replacing the propagator $1/q^2$ between the on-shell legs of the massless
triangle ($p_1^2 = p_2^2 = 0$, $(p_1+p_2)^2 = s$) by $B(q^2)/q^2$, where
$B(q^2)$ is the massive scalar bubble $\gamma = \{e_1,e_2\}$ of mass $m_t$,
and parametrizing $\alpha_{e_1} = \rho y$, $\alpha_{e_2} = \rho(1-y)$
($a = y(1-y)$) with $(1-\rho)(z_1,z_2,z_3)$ ($z_1$ on $1/q^2$) gives
$U_G = \rho U_{\mathrm{red}}$, $U_{\mathrm{red}} = 1 - \rho + a\rho$, and
\begin{equation}
  \Phi_1 \equiv U_{\mathrm{red}}\Phi_G
  = \rho m_t^2 U_{\mathrm{red}} - s(1-\rho)^2 z_2 z_3.
  \label{eq:sm-phi1}
\end{equation}
Equation~(A4) then gives
\begin{equation}
  I_{2\mathrm{L}}(s,m_t^2;\epsilon)
  = -\big(\mu^2\ee^{\gamma_E}\big)^{2\epsilon}\Gamma(1+2\epsilon)
    \int_0^1\!\dd\rho\,\rho^{\epsilon-1}(1-\rho)^2
    \int_0^1\!\dd y\int_{\Delta_{\mathrm{tri}}}\!\dd\mu_{\mathrm{tri}}(z)\,
    U_{\mathrm{red}}^{-1+3\epsilon}(\Phi_1 - \ii 0)^{-1-2\epsilon}.
  \label{eq:sm-I2L}
\end{equation}
Lifting $B(0)\,I_{\mathrm{tri}}(s;\epsilon)$ with
$B(0) = (\mu^2\ee^{\gamma_E})^\epsilon\Gamma(\epsilon)(m_t^2)^{-\epsilon}$ onto
the same domain via Feynman's parameter identity yields
\begin{equation}
  I_{\mathrm{bnd}}(s,m_t^2;\epsilon)
  = -\big(\mu^2\ee^{\gamma_E}\big)^{2\epsilon}\Gamma(1+2\epsilon)
    \int_0^1\!\dd\rho\,\rho^{\epsilon-1}(1-\rho)^\epsilon
    \int_0^1\!\dd y\int_{\Delta_{\mathrm{tri}}}\!\dd\mu_{\mathrm{tri}}(z)\,
    (\Phi_{\mathrm{bnd}} - \ii 0)^{-1-2\epsilon},
  \label{eq:sm-Ibnd}
\end{equation}
where $\Phi_{\mathrm{bnd}} = \rho m_t^2 - s(1-\rho)z_2 z_3$. In Euclidean kinematics ($s < 0$), both $\Phi_1$ and $\Phi_{\mathrm{bnd}}$
exceed $c(\rho + z_2 z_3)$ near $\rho = 0$ ($c > 0$), while
$|\Phi_1 - \Phi_{\mathrm{bnd}}| \le \rho\,\Phi_{\mathrm{bnd}}$ and
$(1-\rho)^{2-\epsilon}U_{\mathrm{red}}^{-1+3\epsilon} - 1 = \cO(\rho)$ cancel
the $\rho^{-1}$ factor in Eqs.~\eqref{eq:sm-I2L}--\eqref{eq:sm-Ibnd}. The
integrand difference is therefore bounded uniformly for
$\epsilon\in[0,\frac{1}{4}]$ by
$C\rho^\epsilon(\rho + z_2 z_3)^{-1-2\epsilon} \le C(z_2 z_3)^{-1/4}(\rho + z_2 z_3)^{-1}$
near $\rho = 0$ and by $C(1-\rho)^\epsilon$ near $\rho = 1$. Taking
$\epsilon\to 0$ in $-(I_{2\mathrm{L}} - I_{\mathrm{bnd}})$ gives the finite
four-dimensional integral verified in Table~I of the main Letter:
\begin{equation}
  J(s,m_t^2)
  = \int_0^1\!\dd\rho\int_0^1\!\dd y\int_{\Delta_{\mathrm{tri}}}\!\dd\mu_{\mathrm{tri}}(z)\,
    \frac{a\big[s(1-\rho)^2 z_2 z_3 - \rho m_t^2\big(2(1-\rho) + a\rho\big)\big]}
         {U_{\mathrm{red}}(\Phi_1 - \ii 0)(\Phi_{\mathrm{bnd}} - \ii 0)},
  \label{eq:sm-J2L}
\end{equation}
compared there against the dispersive integral obtained from the spectral
representation of $B(q^2)-B(0)$ over the threshold invariant mass squared
$\sigma \ge 4m_t^2$,
\[
  J(s,m_t^2)
  = -\frac{1}{s}\int_{4m_t^2}^\infty\frac{\dd\sigma}{\sigma}
    \sqrt{1-\frac{4m_t^2}{\sigma}}\,
    \left[\mathrm{Li}_2\!\left(1+\frac{s+\ii 0}{\sigma}\right)-\frac{\pi^2}{6}\right].
\]

\section{Two-Loop Higgs Production Amplitudes}
\label{sec:gghhh}

\subsection{Local cancellations on closed fermion loops}
\label{subsec:closed-loop}

In $gg\to H$ and the $gg\to HHH$ topologies with Higgs self-couplings
($E_G = 6, 7$ at two loops; $E_G = 3, 4$ at one loop), individual graphs
develop an overall ultraviolet pole ($a_k = E_G - 2L - k = 0$), and leading
powers of $m_t$ cancel only across all external-gluon insertions.

Consider any closed top-quark loop topology $\mathcal{B}$ with fixed cyclic
order of its $h \in \{1,2,3\}$ scalar vertices and, at two loops, the two
attachments of the internal gluon. Let $P_1,\dots,P_h$ denote the total outgoing
momenta leaving the $h$ scalar vertices on the fermion loop
($\sum_{i=1}^h P_i = p_1 + p_2$). Defining the auxiliary momenta
\begin{equation}
  p_1^H = p_2^H = 0,
  \qquad
  P_i^H = P_i - \frac{p_1 + p_2}{h}
  \qquad (i = 1, \dots, h),
  \label{eq:sm-pH}
\end{equation}
with $p^H = (0,0,P_1^H,\dots,P_h^H)$ ensures $\sum_{i=1}^h P_i^H = 0$. Using
$(\not{q} - m_t)^{-1}\gamma^\mu(\not{q} - m_t)^{-1} = -\partial_{q_\mu}(\not{q} - m_t)^{-1}$,
summing over all insertions $G \in \mathcal{B}$ of the two external gluons
yields a total fermion-loop momentum derivative,
\begin{equation}
  \sum_{G\in\mathcal{B}}
  \int\!\frac{\dd^{DL}\ell}{\big(\ii\pi^{D/2}\big)^L}\,
  \mathcal{I}_G^{\mu\nu}(\ell; p_1=p_2=0, p^H) = 0,
  \label{eq:sm-totderiv}
\end{equation}
identically in $D = 4 - 2\epsilon$ dimensions at orders $(p^H)^0$ and $(p^H)^2$
(odd powers vanish under the trace of an even number of vector vertices).

Setting $\Phi_0 = \Phi_G|_{p=0} > 0$, $\Phi_H = \Phi_G|_{p=p^H}$,
$\phi^H = 1 - \Phi_H/\Phi_0 = \cO((p^H)^2)$, and expanding
$W_{k,G}(p^H) = W_{k,0} + W_{k,2}^H + \cO((p^H)^4)$ inside Eq.~(A4) gives the
subtraction applied to each insertion:
\begin{align}
  a_k = 0:\quad &
  \Gamma(L\epsilon)\,W_{k,0}\Big[(\Phi_G - \ii 0)^{-L\epsilon} - \Phi_0^{-L\epsilon}(1 + L\epsilon\,\phi^H)\Big]
  \xrightarrow{\epsilon\to 0}
  -W_{k,0}\!\left[\ln\!\left(\frac{\Phi_G - \ii 0}{\Phi_0}\right) + \phi^H\right],
  \label{eq:sm-sub-a0} \\[3pt]
  a_k \ge 1:\quad &
  \Gamma(a_k)\!\left[
    W_{k,G}(\Phi_G - \ii 0)^{-a_k}
    - \big(W_{k,0} + W_{k,2}^H + a_k W_{k,0}\phi^H\big)\Phi_0^{-a_k}
  \right].
  \label{eq:sm-sub-ak}
\end{align}
No $W_{k,2}^H$ term enters at $a_k = 0$: for $E_G = 7$ ($L=2$, $k=3$) and
$E_G = 4$ ($L=1$, $k=2$) all quark-propagator momenta are contracted, while for
$E_G = 6$ ($L=2$, $k=2$) and $E_G = 3$ ($L=1$, $k=1$) at most one momentum
remains, whose trace with the two ($L=1$) or four ($L=2$) vector vertices
vanishes. When an $a_k = 0$ diagram
also contains a one-loop subdivergence $\gamma$, combining the
$(\mu^2\ee^{\gamma_E})^{2\epsilon}\Gamma(2\epsilon)$ boundary term with its
counterterm multiplying the $(\mu^2\ee^{\gamma_E})^{\epsilon}\Gamma(\epsilon)$
reduced integral cancels all $1/\epsilon$, $\gamma_E$, and $\ln U_{G/\gamma}$
terms, leaving
\begin{equation}
  W_{k,0}\!\left\{
    -\big(B_0\ln\mu^2 + B_{\mathrm{fin}}\big)\!
      \left[\ln\!\left(\frac{\Phi_{G/\gamma}-\ii 0}{\Phi_{0,G/\gamma}}\right)+\phi^H_{G/\gamma}\right]
    +\frac{B_0}{2}\Big[\ln^2\!\big(\Phi_{G/\gamma}-\ii 0\big)-\ln^2\Phi_{0,G/\gamma}+2\phi^H_{G/\gamma}\ln\Phi_{0,G/\gamma}\Big]
  \right\},
  \label{eq:sm-sub-a0-bnd}
\end{equation}
where $B_0 = 4$ and $B_{\mathrm{fin}} = -4 - c_m$ for a Yukawa vertex
($B_0 = 1$ and $B_{\mathrm{fin}} = -2$ for a quark-gluon vertex, in units of
$C_F\alpha_s/(4\pi)$), so each vertex contributes $+\ln\mu^2$ and cancels the
$-\ln\mu^2$ from the $n_t = n_H + 2$ self-energy insertions around the closed
loop via Eqs.~\eqref{eq:sm-deltam}--\eqref{eq:sm-z2-cancel}.

\subsection{Triple-Higgs kinematics and opposite-helicity amplitudes}
\label{subsec:pphys}

For $g(p_1)+g(p_2)\to H(p_3)+H(p_4)+H(p_5)$, the $588$ two-loop diagrams
separate into $360$ ($g_t^3$), $180$ ($g_t^2\lambda_3$), $36$ ($g_t\lambda_3^2$),
and $12$ ($g_t\lambda_4$), alongside $50$ one-loop diagrams ($24, 18, 6, 2$) and
$432$ counterterm insertions ($240, 144, 36, 12$). In the $s$-channel
combinations $g_t\lambda_3^2$ and $g_t\lambda_4$, angular-momentum conservation
enforces $\cM_L^{+-} = 0$, while $\cM_2^{++}/\cM_1^{++}$ equals the $gg\to H^*$
ratio of Table~I in the main Letter at $s = 9\,m_t^2$; our numerical five-point
results agree with this ratio to relative differences of $5.4\times 10^{-6}$
($g_t\lambda_3^2$) and $5.1\times 10^{-6}$ ($g_t\lambda_4$).

The noncoplanar physical point $\mathcal{P}_{\mathrm{phys}}$ of Table~II in the
main Letter ($m_t = 1$, $m_H^2 = 12/23$) has invariants
\begin{equation}
  s = 9,
  \qquad
  s_{34} = \frac{81}{23},
  \qquad
  s_{35} = \frac{741}{230},
  \qquad
  s_{45} = \frac{879}{230},
  \qquad
  t_{13} \approx -1.2176,
  \qquad
  t_{14} \approx -2.3917,
  \label{eq:sm-pphys}
\end{equation}
with explicit four-momenta in Table~\ref{tab:sm-momenta} and opposite-helicity
amplitudes $\cM_L^{+-}$ in Table~\ref{tab:sm-helicity} (all sixteen tensor
components are archived in the ancillary data). At one loop, our results agree
with Refs.~\cite{Xu:2026pnn,Campbell:2025llb} to all quoted digits.

\begin{table}[!ht]
\caption{Four-momenta $p_i^\mu = (E_i,p_i^x,p_i^y,p_i^z)$ at
$\mathcal{P}_{\mathrm{phys}}$ in units of $m_t = 1$ ($m_H^2 = 12/23$).}
\label{tab:sm-momenta}
\begin{ruledtabular}
\footnotesize
\begin{tabular}{lrrrr}
Particle & $E$ & $p^x$ & $p^y$ & $p^z$ \\
\hline
$p_1$ (incoming $g$) & $+1.5000000000000000$ & $+0.0000000000000000$ & $+0.0000000000000000$ & $+1.5000000000000000$ \\
$p_2$ (incoming $g$) & $+1.5000000000000000$ & $+0.0000000000000000$ & $+0.0000000000000000$ & $-1.5000000000000000$ \\
$p_3$ (outgoing $H$) & $+0.9500000000000000$ & $+0.4936465907121603$ & $+0.0000000000000000$ & $+0.3702349430341202$ \\
$p_4$ (outgoing $H$) & $+1.0500000000000000$ & $-0.5486267856595040$ & $+0.5230204326527167$ & $+0.0788615663672939$ \\
$p_5$ (outgoing $H$) & $+1.0000000000000000$ & $+0.0549801949473436$ & $-0.5230204326527167$ & $-0.4490965094014142$ \\
\end{tabular}
\end{ruledtabular}
\end{table}

\begin{table}[!ht]
\caption{Opposite-helicity amplitudes $\cM_1^{+-}$ and $\cM_2^{+-}$ ($T_F C_F$)
for $gg\to HHH$ at $\mathcal{P}_{\mathrm{phys}}$ ($m_t = 1$), renormalized on
shell at fixed $\alpha_s$.}
\label{tab:sm-helicity}
\begin{ruledtabular}
\footnotesize
\renewcommand{\arraystretch}{1.22}
\begin{tabular}{lcc}
\rule[-1.2ex]{0pt}{3.6ex}Coupling & $\cM_1^{+-}$ & $\cM_2^{+-}$ \\
\hline
\rule{0pt}{2.6ex}$g_t^3$          & $-2.6749 - 0.5234\,\ii$ & $+7.208(28) - 11.740(28)\,\ii$ \\
$g_t^2\lambda_3$ & $+0.6187 - 0.1828\,\ii$ & $+2.1861(29) + 2.3157(30)\,\ii$ \\
$g_t\lambda_3^2$ & $0$                     & $0$ \\
$g_t\lambda_4$   & $0$                     & $0$ \\
\end{tabular}
\end{ruledtabular}
\end{table}

\section{Consistency Checks and Heavy-Top Limit}
\label{sec:checks}

\subsection{Ward-identity, scale, and cancellation checks}
\label{subsec:consistency-checks}

With $\|A\|_\infty = \max_{\mu,\nu}|A^{\mu\nu}|$, Table~\ref{tab:sm-consistency}
reports the normalized Ward-identity ratios
\begin{equation}
  r_{p_1}
  = \frac{\max_\nu\big|p_{1\mu}\cM_L^{\mu\nu}\big|}{p_1^0\,\|\cM_L\|_\infty},
  \qquad
  r_{p_2}
  = \frac{\max_\mu\big|\cM_L^{\mu\nu}p_{2\nu}\big|}{p_2^0\,\|\cM_L\|_\infty},
  \label{eq:sm-ward-res}
\end{equation}
and the condition number
$\kappa_{\mathcal{B}}^{\mathrm{ren}} = \sum_{\mathcal{B}}|\cM_{\mathcal{B}}^{\mathrm{ren},\,++}|/|\cM_2^{++}|$.
Each renormalized fermion-loop topology $\mathcal{M}_{\mathcal{B}}^{\mathrm{ren}}$
satisfies the Ward identities for the external gluons within integration
uncertainty. Contracting the quark-gluon vertex with the internal gluon momentum $k$ gives
$(\not{q}+\not{k}-m_t)^{-1}\not{k}(\not{q}-m_t)^{-1}
= (\not{q}-m_t)^{-1} - (\not{q}+\not{k}-m_t)^{-1}$, canceling pairwise up to
a loop-momentum shift when summed over gluon insertions. Scale independence
holds analytically across all combinations and is verified numerically between
$\mu = m_t$ and $\mu = 3\,m_t$ for $gg\to H$, $g_t\lambda_4$, and
$g_t^2\lambda_3$; exchange of the external gluons and cyclic permutation of the
Higgs momenta hold on $g_t^2\lambda_3$ within $1.4$ standard errors across all
helicities.

\begin{table}[!ht]
\caption{Two-loop consistency checks across $gg\to H$ and $gg\to HHH$
($T_F C_F$) at $\mathcal{P}_{\mathrm{phys}}$, reporting the relative change
$|\cM_2^{++}(3m_t)-\cM_2^{++}(m_t)|/|\cM_2^{++}(m_t)|$ where evaluated numerically.}
\label{tab:sm-consistency}
\begin{ruledtabular}
\footnotesize
\begin{tabular}{lccc}
Process / Coupling & Ward identity $(r_{p_1}, r_{p_2})$ & Relative change ($\mu\to 3m_t$) & $\kappa_{\mathcal{B}}^{\mathrm{ren}}$ ($\cM_2^{++}$) \\
\hline
$gg\to H$ ($4$ values of $s$) & --- & $< 10^{-4}$ & $1.0$ \\
$gg\to HHH$ ($g_t^3$, $360$) & $(5.1\times 10^{-4},\,4.6\times 10^{-4})$ & --- & $1.7$ \\
$gg\to HHH$ ($g_t^2\lambda_3$, $180$) & $(3.1\times 10^{-4},\,2.8\times 10^{-4})$ & $2.4\times 10^{-3}$ & $1.8$ \\
$gg\to HHH$ ($g_t\lambda_3^2$, $36$) & $(7.7\times 10^{-7},\,3.0\times 10^{-6})$ & --- & $1.0$ \\
$gg\to HHH$ ($g_t\lambda_4$, $12$) & $(7.5\times 10^{-7},\,3.3\times 10^{-6})$ & $< 10^{-5}$ & $1.0$ \\
\end{tabular}
\end{ruledtabular}
\end{table}

\subsection{Heavy-top limit}
\label{subsec:heavy-top}

For $m_t^2 \gg s, m_H^2$, the two-loop $T_F C_F$ matching coefficient gives
$\cM_2^{++}/\cM_1^{++} = -3 + \cO(s/m_t^2)$~\cite{Shifman:1979eb,Djouadi:1991tka,Spira:1995rr}.
Table~\ref{tab:sm-heavy-top} confirms this scaling for $g_t^3$ at
$m_t \in \{10, 20, 40\}$ with fixed momenta from $\mathcal{P}_{\mathrm{phys}}$,
where doubling $m_t$ reduces $|\operatorname{Re}(\cM_2^{++}/\cM_1^{++})+3|$
by roughly a factor of four.

\begin{table}[!ht]
\caption{Approach of the five-point $g_t^3$ ratio to $-3$ at fixed $s = 9$ and
$m_H^2 = 12/23$~\cite{Shifman:1979eb,Djouadi:1991tka,Spira:1995rr}, together
with $\max(r_{p_1},r_{p_2})$ and $\kappa_{\mathcal{B}}^{\mathrm{ren}}$.}
\label{tab:sm-heavy-top}
\begin{ruledtabular}
\footnotesize
\begin{tabular}{rcccc}
$m_t$ & $\operatorname{Re}(\cM_2^{++}/\cM_1^{++})$ & $|\operatorname{Re}(\cM_2^{++}/\cM_1^{++}) + 3|$ & Ward-identity check & $\kappa_{\mathcal{B}}^{\mathrm{ren}}$ ($\cM_2^{++}$) \\
\hline
$10$ & $-2.9046$ & $0.0954$ & $5.7\times 10^{-4}$ & $4.5$ \\
$20$ & $-2.9763$ & $0.0237$ & $3.5\times 10^{-4}$ & $4.4$ \\
$40$ & $-2.9941$ & $0.0059$ & $2.7\times 10^{-4}$ & $4.3$ \\
\end{tabular}
\end{ruledtabular}
\end{table}

\vspace{-1.0em}
\renewcommand{\bibfont}{\footnotesize}
\setlength{\bibsep}{0pt}